\documentclass{aa}  

\usepackage{graphicx}
\usepackage{txfonts}
\usepackage[colorlinks=true,
    linkcolor=blue,
    citecolor=blue,
    filecolor=magenta,      
    urlcolor=cyan]{hyperref}
\usepackage{graphicx}	
\usepackage{amsmath}	
\usepackage{amssymb}	
\usepackage{comment}
\usepackage{bigstrut}
\usepackage{multirow}
\usepackage{xcolor}
\usepackage{pifont}
\newcommand{\labsim}[1]{\fontfamily{qcr}\selectfont \textbf{#1}}

\defcitealias{Bollati26}{BW26}

\begin{document}
\nolinenumbers
\renewcommand{\linenumbers}{}
   \title{The metallicity gradient along the tail of JW100: evidence for mixing between stripped gas and the hot wind}
   \titlerunning{The metallicity gradient along the tail of JW100}

%

   \author{F. Bollati\inst{1}\fnmsep\thanks{Corresponding author: fbollati@aip.de},  R. Weinberger\inst{1}, N. Dusch\inst{1} \and T. Thomas\inst{1}
        }

   \institute{Leibniz Institute for Astrophysics Potsdam (AIP), An der Sternwarte 16, 14482 Potsdam, Germany}

   \date{Received XXXX}
   \authorrunning{F. Bollati et al.}

 
\abstract {The tails of jellyfish galaxies host star-forming gas whose metallicity
decreases with distance from the disc. This decrease has been attributed
either to the outside-in stripping of a disc with a radial metallicity
gradient, or to mixing of the stripped gas with the metal-poor surrounding
medium.
We investigate the origin of the metallicity gradient observed along the tail
of the GASP jellyfish galaxy JW100, and use it to constrain the efficiency of
mixing between the stripped gas and the hot wind.
We performed idealised wind-tunnel simulations of JW100 with the multi-fluid
version of \textsc{arepo} and a sub-grid model for the exchange of mass and
momentum between cold and hot gas through mixing and drag, previously
calibrated on simulations of galactic outflows. We varied the mixing
efficiency, $f_\textrm{mix}$, and considered two wind setups: the intracluster medium (ICM), and an
effective wind mimicking a circumgalactic medium (CGM) retained by the galaxy.
Without mixing, ram pressure carries the disc gradient into the tail, but the
resulting gradient is much shallower than observed. Mixing with the metal-poor wind is required, 
and the observed gradient is reproduced for $f_\textrm{mix}\simeq0.02$ and $0.03$ in the effective 
CGM and ICM wind runs, respectively. Mixing dominates the
acceleration of the stripped gas in the ICM case, while drag dominates in the
CGM case, and in both cases mixing and drag each provide
at least 40\% of the acceleration of the cold gas in the tail.
The same sub-grid model that describes galactic outflows reproduces the
metallicity of jellyfish tails. This suggests that the same multiphase physics,
mixing and drag between cold and hot gas, shapes both outflows driven by
internal feedback and tails driven by an external wind.}
   \maketitle


\section{Introduction}

Galaxies falling into a cluster move at high velocity through the hot
intracluster medium (ICM) and experience a ram pressure that can strip their
interstellar medium (ISM) \citep{GunnGott72}. In the most extreme cases, the
stripped gas forms tails extending for tens of kpc behind the galaxy, giving
these objects the name of jellyfish galaxies. 
Since the stripped ISM is metal-rich
and the ICM is metal-poor, the gas-phase metallicity of the tail traces how
much the two media mix.

Using MUSE observations from the GASP survey \citep{Poggianti17},
\citet{Franchetto21} measured the oxygen abundance along the tails of three
jellyfish galaxies. They found that it decreases with distance from the disc,
and inferred that more than 40\% of the gas in the most metal-poor clumps is
cooled ICM. Other studies also find tail metallicities intermediate between
those of the ISM and the ICM \citep{Fossati16,Gullieuszik17,Bellhouse19}, and
\citet{Sun21} interpret the tight correlation between the H$\alpha$ and X-ray
emission of stripped tails as a signature of mixing between the two media. A gradient along the tail
could also arise from outside-in stripping of a disc with a radial metallicity
gradient \citep[e.g.][]{Poggianti17,Bellhouse19}, but \citet{Franchetto21} argue that this alone cannot explain the observations.

Hydrodynamical simulations support the role of mixing. \citet{Tonnesen21} find
that in a dense and slow wind, mixing makes the ICM cool onto the stripped
clouds, which accrete more and more ICM as they move away from the disc. This
both accelerates the clouds and lowers their metallicity along the tail. \citet{Lee22} find that the
stripped ISM dominates the dense gas near the disc, while farther away the
dense gas forms mostly in situ out of the ICM.
The medium that mixes with the stripped ISM, however, need not be the ICM
itself. Recent simulations suggest that, contrary to the common assumption of early removal during infall, the circumgalactic medium (CGM) can survive for hundreds of Myr in massive galaxies, as the gas disc hydrodynamically shields the downstream CGM. This allows it to envelop the ISM while supplying much of the gas in the tail \citep{Ghosh24,Sparre24}, unlike in dwarf satellites, where CGM is rapidly stripped \citep{Zhu24}.


Traditional simulations of jellyfish galaxies must resolve the interaction between cold clouds and hot
wind, which takes place on scales of pc or less, far below the resolution of typical
galaxy-scale simulations. In
this work we take a complementary approach. We use the multi-fluid version of
\textsc{arepo} \citep{Weinberger23} with the sub-grid model of
\citet{Bollati26} (hereafter BW26), which follows the cold and hot phases separately and
describes their exchange of mass and momentum through mixing and drag explicitly via source terms. We apply
it to wind-tunnel simulations of JW100, one of the galaxies studied by
\citet{Franchetto21}, with either an ICM wind or a wind that mimics a retained
CGM. By comparing simulated and observed metallicity profiles, we constrain the
efficiency of mixing in jellyfish tails and the relative role of mixing and
drag in accelerating the stripped gas.

The paper is structured as follows. Section~\ref{sec:methods} describes the
numerical method, Section~\ref{sec:setup} the initial conditions and the
simulation suite, Section~\ref{sec:results} our results and
Section~\ref{sec:conclusions} our conclusions.

\section{Methods} \label{sec:methods}

To address the origin of the metallicity gradients of jellyfish galaxies, we
run a suite of idealised wind-tunnel simulations of the GASP galaxy JW100
\citep{Poggianti19b}, using the multi-fluid version of \textsc{arepo}
\citep{Springel2010, Weinberger23} with the sub-grid model for phase interactions of
\citetalias{Bollati26}. Each resolution element contains the conserved quantities
(mass, momentum and energy) of two gas phases: a cold phase at
$T_\textrm{cold} = 10^4$\,K and a hot phase with $T_\textrm{hot} \geq 10^4$\,K.
Each phase evolves through the fluxes exchanged with neighbouring cells and
through sub-grid source terms that describe the interaction between the phases
within the cell.
\citetalias{Bollati26} derived these source terms by assuming that i) the cold phase
in a cell is a population of unresolved clouds, with a mass function taken from
high-resolution multiphase outflow simulations \citep{Warren25}, and
ii) each cloud interacts with the hot phase as in high-resolution
cloud-crushing simulations. The relative motion
between a cloud and the hot medium creates a turbulent mixing layer, where
turbulence and cooling exchange mass, and hence momentum and energy, between the
phases, while the hot flow also exerts a drag force
on the clouds. We use the semi-analytic
prescriptions of \citet{Fielding22} for both processes, integrated over the
cloud population of each cell. The model is calibrated against
high-resolution simulations of the M82 outflow that resolve the cold clouds
\citep{Schneider20}. In the following we adopt the sub-grid parameters of the fiducial run of \citetalias{Bollati26},
except for the mixing efficiency $f_\textrm{mix}$, which scales the mass
exchange due to mixing (Eqs. 1,2, and 4 in \citetalias{Bollati26}). 

The metallicity of each phase is tracked by a passive scalar, which is advected with its own phase and
exchanged between the phases together with the mass transferred by the source terms, as described in \citetalias{Bollati26}.
Unlike in \citetalias{Bollati26}, where the cooling rate assumed a
fixed metallicity, the radiative cooling of the hot phase here depends on its
local metallicity. Radiative cooling and heating are described in more detail in
Appendix~\ref{app:cooling}.

\section{Setup and simulation suite} \label{sec:setup}

JW100 is the most massive jellyfish galaxy of the GASP sample, located at a projected distance of only 83\,kpc from the centre of Abell~2626 \citep{Poggianti19b}.
Its H$\alpha$ tail extends for at least 50\,kpc beyond the stellar disc, and the gas metallicity of the star-forming clumps in the tail displays a gradient as it decreases with distance from the disc \citep{Franchetto21}. We model this system components as outlined below. 


\subsection{The galaxy}

We model JW100 following the mass model of \citet[][Appendix A]{Poggianti19b}.
The model consists of a stellar bulge and disc, with a total stellar mass
$M_\star = 2.8\times10^{11}\,M_\odot$, embedded in a dark matter halo of
$1.2\times10^{13}\,M_\odot$, all included as static analytic potentials. The
gas content of JW100 before stripping is not observationally constrained. We
assume a gas mass of $M_\textrm{gas}\simeq8.9\times10^{9}\,M_\odot$, based on
the \textsc{Hi} scaling relations of \citet{Catinella18}, distributed in an
exponential disc at $10^4$\,K in rotational and vertical hydrostatic
equilibrium. Following the observations of \citet{Franchetto20,Franchetto21grad},
the gas disc has a shallow radial metallicity gradient, normalised to
$12+\log(\textrm{O/H}) = 9.24$ at the effective radius. The galaxy is placed in
a box of side $431$\,kpc, with its disc axis inclined by $45^\circ$ with
respect to the ICM wind, which enters from the bottom of the box. The setup is
described in detail in Appendix~\ref{app:galaxy}.

\subsection{The wind}

We model the wind experienced by the galaxy as it falls into the cluster by
injecting hot gas at the bottom of the box, blowing along positive $z$-axis, with a
prescribed density $\rho_\textrm{wind}$, temperature $T_\textrm{wind}$,
metallicity $Z_\textrm{wind}$ and velocity $v_\textrm{wind}$
(Appendix~\ref{app:wind}). We consider two scenarios for the fate of the
CGM of JW100. In the first, following
\citet{Poggianti19b}, the CGM was stripped early during infall and the ISM
interacts directly with the ICM. The wind then has the ICM properties measured
with \textit{Chandra} near JW100 ($\rho = 5.8\times10^{-27}$\,g\,cm$^{-3}$,
$T = 4.1\times10^{7}$\,K, $Z = 0.36\,Z_\odot$), with
$v = 2000$\,km\,s$^{-1}$. In the second, motivated by recent simulations that
find CGM stripping timescales of a few hundred Myr
\citep{Ghosh24,Sparre24}, part of the CGM survives and shields the ISM. We
model it as an \emph{effective} CGM wind, i.e.\ the CGM gas pushed onto the
galaxy by the ICM. This wind is denser, colder and slower
($\rho\simeq1.1\times10^{-26}$\,g\,cm$^{-3}$, $T\simeq2.2\times10^{7}$\,K,
$v = 500$\,km\,s$^{-1}$, $Z = 0.36\,Z_\odot$), has the same thermal pressure
as the ICM and a ram pressure about eight times lower
(Appendix~\ref{app:wind} and \ref{app:derivation CGM}).

\subsection{The simulation suite}

To investigate the role of mixing in shaping the metallicity gradients along jellyfish tails, we ran a set of simulations with different mixing efficiencies $f_\mathrm{mix}$ and compared them with the observations of JW100 by \citet[][their Fig.~1]{Franchetto21}. The values of $f_\mathrm{mix}$ are guided by \citetalias{Bollati26}, where we calibrated this parameter to the range $0.003$--$0.03$.
For the Jellyfish setup, we therefore ran simulations with $f_\mathrm{mix} = 0.003$, $0.01$ and $0.03$, plus one without mixing ($f_\mathrm{mix} = 0$). The sub-grid drag force between unresolved clouds and the hot phase is active in all runs. The run without mixing therefore tests whether drag alone, acting on a disc with an initial metallicity gradient, can produce the observed gradient along the tail without any dilution by the metal-poor ambient gas.
As a benchmark, we also ran a simulation without mixing and without an initial gradient, in which the disc metallicity is uniform and equal to the maximum metallicity of the runs with a gradient ($Z=3.9 Z_\odot$). In all these runs, the wind injected at the bottom of the box has the properties of the ICM. Finally, we ran one simulation with the effective CGM wind, with the initial disc gradient and $f_\mathrm{mix} = 0.02$. As discussed below, this is the mixing value that allow to best match the observation in the case of CGM wind. The simulations and their main features are listed in Table~\ref{tab:sims}.

\begin{table}
\caption{Simulation suite.}
\label{tab:sims}
\centering
\begin{tabular}{lcccc}
\hline\hline
Label & $f_\mathrm{mix}$ & Disc grad. & Wind & $t_\mathrm{sel}$ (Myr) \\
\hline
\labsim{g\_f0}       & 0     & yes & ICM      & 99.8  \\
\labsim{g\_f003}     & 0.003 & yes & ICM      & 95.0  \\
\labsim{g\_f01}      & 0.01  & yes & ICM      & 88.1  \\
\labsim{g\_f03}      & 0.03  & yes & ICM      & 76.3  \\
\labsim{ng\_f0}      & 0     & no  & ICM      & 96.9  \\
\labsim{g\_f02\_CGM} & 0.02  & yes & eff.\ CGM & 115.5 \\
\hline
\end{tabular}
\tablefoot{Columns: simulation label; mixing efficiency; presence of the initial radial metallicity gradient in the disc (Eq.~\ref{eq:met_gradient}); injected wind type; time of the snapshot used in the analysis. 
}
\end{table}

\section{Results} \label{sec:results}
\begin{figure*}
    \centering
    \includegraphics[width=0.90\linewidth]{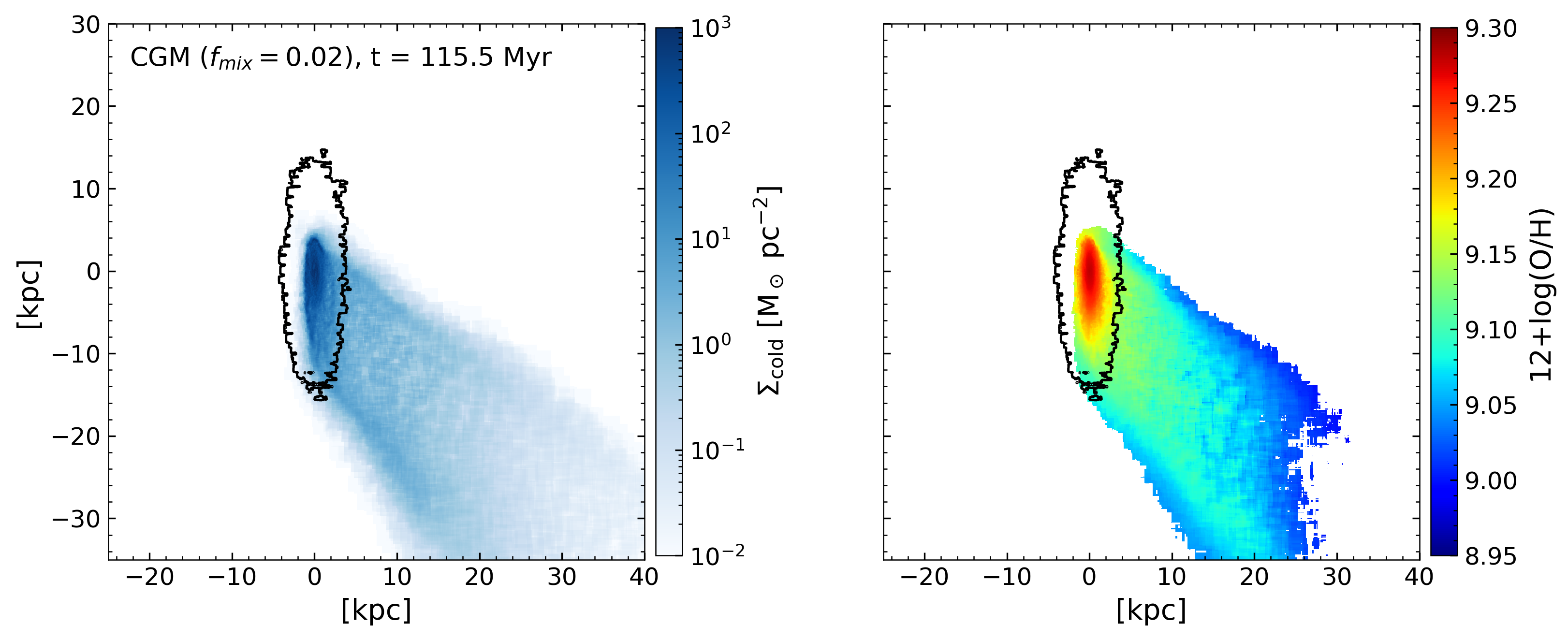}
    \caption{Run {\labsim{g\_f02\_CGM}} at $t=115.5$\,Myr. \textit{Left}: projected cold gas surface density. \textit{Right}: cold gas metallicity, shown where $\Sigma_\mathrm{cold}\geq0.1\,\mathrm{M_\odot\,pc^{-2}}$. The black contour outlines the initial disc: it is the $\Sigma_\mathrm{cold}=1\,\mathrm{M_\odot\,pc^{-2}}$ level of the cold gas in the initial conditions, projected in the same way.}
    \label{fig:Map}
\end{figure*}
To compare simulations and observations at the same evolutionary stage, we analyse each run at the time when its cold tail is as long as the H$\alpha$ tail of JW100, $\sim 50$\,kpc \citep{Poggianti19b}. We measure the tail length on mock maps of the cold gas surface density, $\Sigma_\mathrm{cold}$, projecting the simulation so that the disc is seen at an inclination of $75^\circ$, as observed, see Appendix \ref{app:maps} for more details. 
One such map is shown in the left panel of Fig.~\ref{fig:Map} for the {\labsim{g\_f02\_CGM}} run, rotated so that the major axis of the disc is vertical, as in Fig.~7 of \citet{Poggianti19b}.  For each run we select the first snapshot where the galaxy cold tail is $\gtrsim 50$ \,kpc long; the corresponding times are listed in Table~\ref{tab:sims}.
For the selected snapshots we also compute maps of the cold gas metallicity, in the same way (see Appendix \ref{app:maps}). The right panel of Fig.~\ref{fig:Map} shows the cold-mass-weighted metallicity 
for the {\labsim{g\_f02\_CGM}} run, converted to $12+\log(\mathrm{O/H}) = \log(Z/Z_\odot) + 8.69$. It is shown only where\footnote{This threshold is applied to exclude low-density wind regions surrounding the tail, where the cold-phase fraction is small.} $\Sigma_\mathrm{cold} \geq 0.1\,\mathrm{M_\odot\,pc^{-2}}$, and can be compared qualitatively with Fig.~1 of \citet{Franchetto21}.

\begin{figure}
    \centering
    \includegraphics[width=0.92\linewidth]{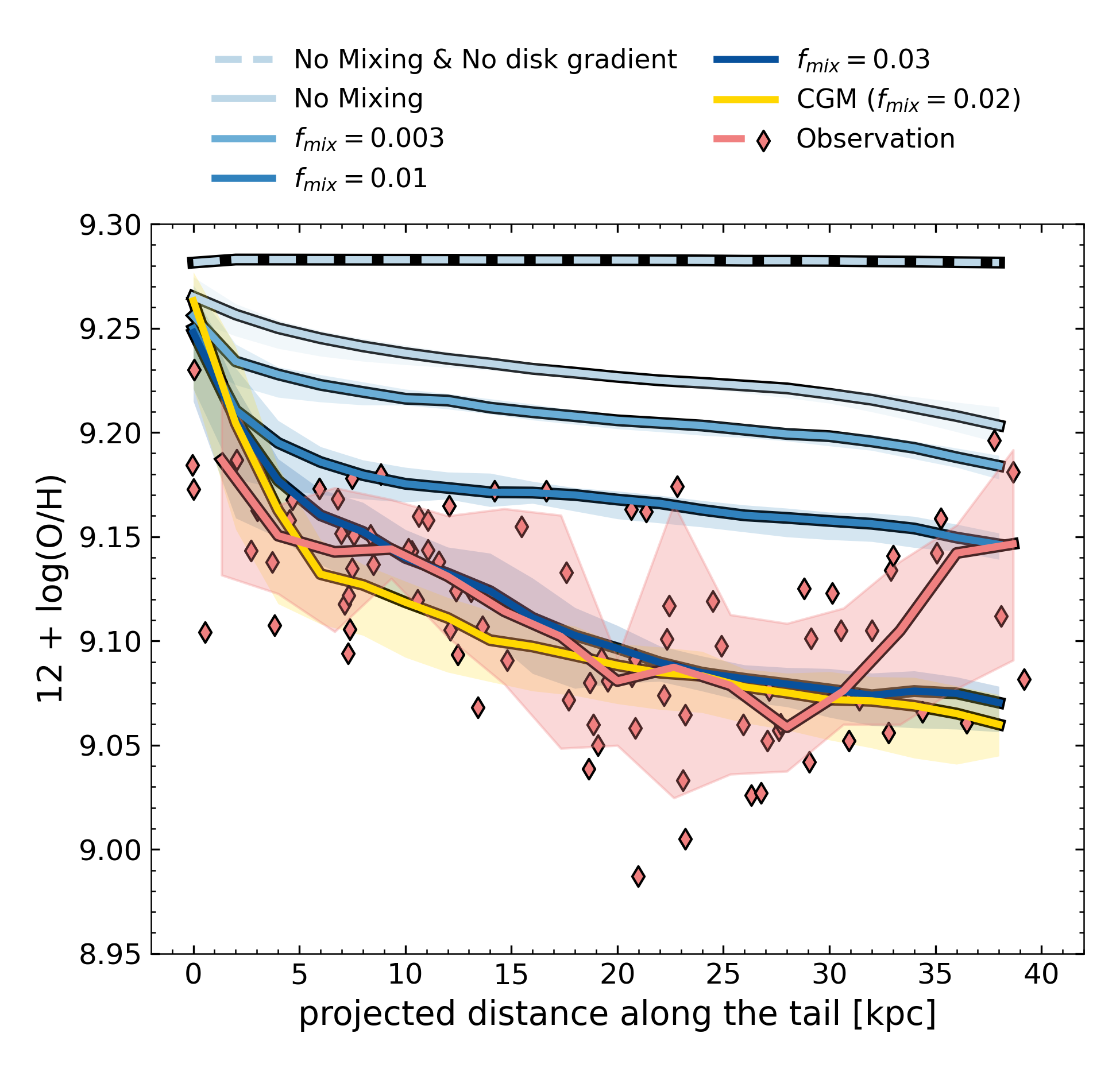}
    \caption{Metallicity profiles along the tail at the selected snapshots. Lines show the $\Sigma_\mathrm{cold}$-weighted median of $12+\log(\mathrm{O/H})$ of the pixels with $\Sigma_\mathrm{cold}\geq0.1\,\mathrm{M_\odot\,pc^{-2}}$, in 2\,kpc bins of projected distance along the tail. Shaded areas show the 10th--90th percentile range (not shown for {\labsim{ng\_f0}}). Red diamonds are the measurements of \citet{Franchetto21} in JW100, and the red line and band are their median and 10th--90th percentiles.}
    \label{fig:profiles}
\end{figure}
We then used these metallicity maps to compute the metallicity profiles along the tail at the selected snapshots of all simulations (Table~\ref{tab:sims}). Fig.~\ref{fig:profiles} compares them with the observations of JW100 by \citet{Franchetto21}. The red diamonds are the measurements of \citet{Franchetto21}, who derived the metallicity as a function of the projected distance from the galaxy disc along each of the sub-tails of JW100. Here we combine the measurements of all sub-tails. The red line and shaded band show their median and 10th--90th percentile range, computed in 15 bins of projected distance between 0 and 40\,kpc. 
The computation of metallicity profiles along the tail from the metallicity map of simulations is described in Appendix \ref{app:profiles}.

Without mixing and without an initial gradient ({\labsim{ng\_f0}}), the tail keeps the disc metallicity and the profile is flat at $12+\log(\mathrm{O/H})\simeq9.28$. With an initial disc gradient and no mixing ({\labsim{g\_f0}}), ram pressure displaces the disc gas into the tail and produces a metallicity gradient there. This gradient, however, is much shallower than observed, indicating that mixing with the metal-poor wind is needed to recover the observed gradient. Including mixing makes the gradient steeper, and the decrease over 40\,kpc grows with $f_\mathrm{mix}$. Only the runs {\labsim{g\_f03}} and {\labsim{g\_f02\_CGM}} reproduce the observations, following the observed median within the scatter up to $\sim30$\,kpc. 

\begin{figure}
    \centering
    \includegraphics[width=0.92\linewidth]{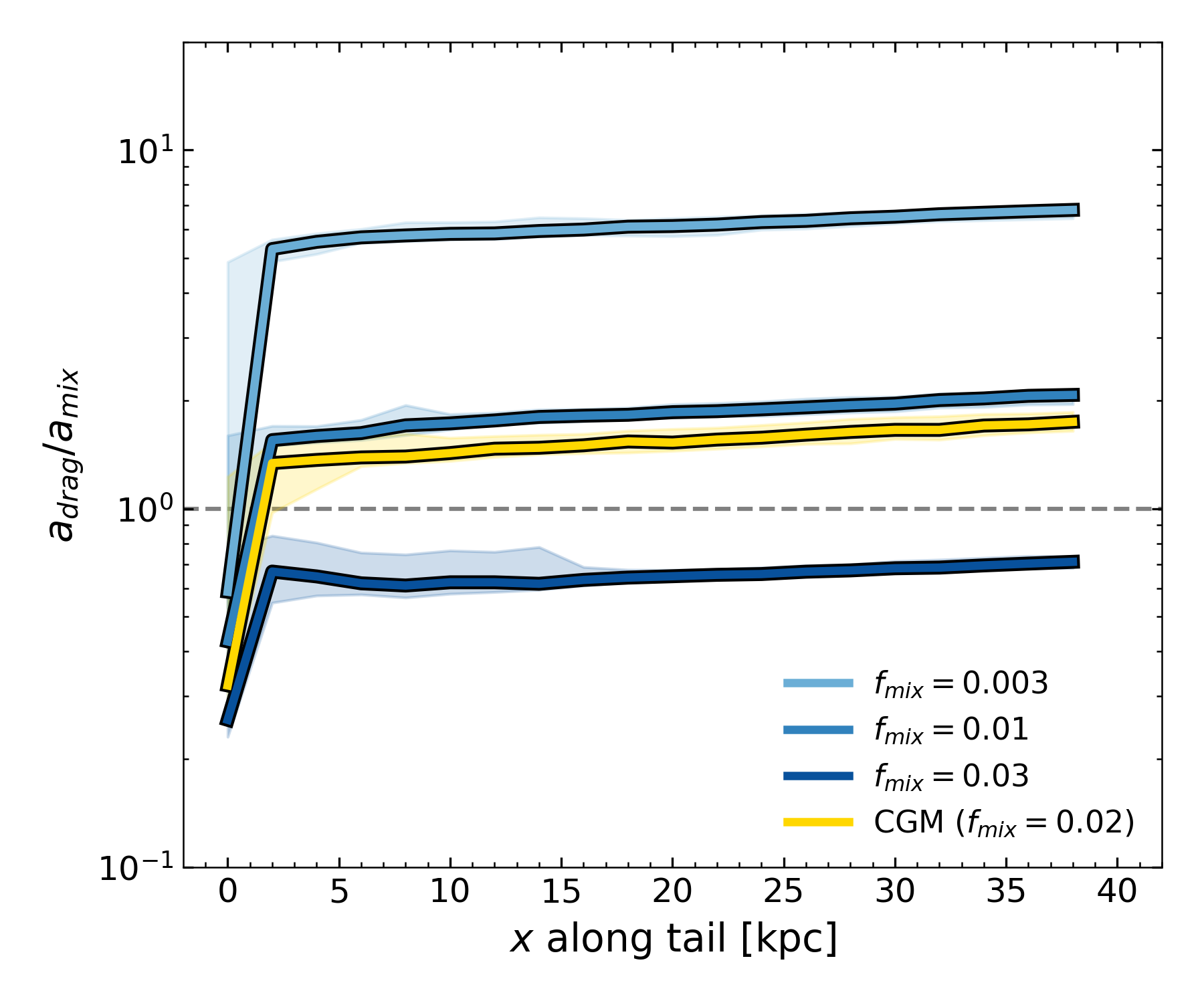}
    \caption{Ratio between the drag and the mixing acceleration of the cold gas along the wind direction, $a_\mathrm{drag}/a_\mathrm{mix}$, as a function of the distance along the tail, at the selected snapshots. Lines show the median and shaded areas the 10th--90th percentile range of the cold-gas cells in each 2\,kpc bin, weighted by the cold gas density (Appendix~\ref{app:acc}). The dashed line marks $a_\mathrm{drag}=a_\mathrm{mix}$.}
    \label{fig:acc}
\end{figure}
Figure~\ref{fig:acc} shows, for all runs with mixing, the ratio between the
accelerations of the cold gas in the tail due to drag and to mixing, both
measured along the wind direction (Appendix~\ref{app:acc}). The ratio is nearly
constant along the tail and decreases with increasing $f_\mathrm{mix}$. In
{\labsim{g\_f03}}, mixing becomes the dominant channel
($a_\mathrm{drag}/a_\mathrm{mix} \simeq 0.6$), as also found by
\citet{Tonnesen21} in simulations where the galaxy is directly exposed to the
ICM wind. In {\labsim{g\_f02\_CGM}}, instead, the cold gas is accelerated
mainly by drag ($a_\mathrm{drag}/a_\mathrm{mix} \simeq 1.5$). 
This is partly due to the lower $f_\mathrm{mix}$ and partly to the lower density contrast
between the clouds and the hot phase, as discussed in Appendix~\ref{app: acc ratio}. 

In Appendix~\ref{app:dilution} we present a simple analytic model that links the metallicity dilution of
the tail to the acceleration of its cold gas, since both are driven by mixing with the hot wind. The model
allows us to estimate the ratio $a_\mathrm{drag}/a_\mathrm{mix}$ directly from the observed metallicity
gradient along the tail, given a few additional properties of the system: the metallicity gradient of the
disc, the metallicity and velocity of the hot wind, and at least one measurement of the cold-gas velocity in
the tail.


\section{Conclusions} \label{sec:conclusions}

We performed idealised wind-tunnel simulations of JW100, a massive jellyfish
galaxy of the GASP survey \citep{Poggianti19b}, with the multi-fluid version of
\textsc{arepo} \citep{Weinberger23} and the sub-grid model for phase
interactions of \citetalias{Bollati26}. Our aim was to investigate the origin of the
metallicity gradient observed along its tail \citep{Franchetto21}. We varied the
efficiency of mixing between the gas phases, $f_\textrm{mix}$, and considered
two winds: the ICM measured at the position of JW100, and an effective CGM wind
that mimics a CGM retained by the galaxy and shielding it from the ICM. Our main
results are:
\begin{itemize}
    \item Ram pressure stripping alone carries the radial metallicity gradient of the disc into
  the tail \citep[as suggested by][]{Poggianti17}, but without mixing with the
  metal-poor wind this gradient is much shallower than observed. Mixing steepens
  the gradient, and more so for larger $f_\textrm{mix}$. The observed gradient is
  reproduced for $f_\textrm{mix}\simeq0.02$--$0.03$, by {\labsim{g\_f03}} with an
  ICM wind and by {\labsim{g\_f02\_CGM}} with an effective CGM wind
  (Fig.~\ref{fig:profiles}).

\item The relative contribution of mixing and drag to the acceleration of the
  stripped cold gas depends on $f_\textrm{mix}$ and on the wind properties
  (Fig.~\ref{fig:acc}). A larger $f_\textrm{mix}$ increases the contribution of
  mixing, while a galaxy that retains part of its CGM, modelled with the
  effective CGM wind of {\labsim{g\_f02\_CGM}}, experiences a relative stronger drag than
  one exposed directly to the ICM. In both runs that reproduce the observed
  metallicity gradient ({\labsim{g\_f03}} and {\labsim{g\_f02\_CGM}}), mixing
  and drag each provide at least $\sim40\%$ of the total (drag + mixing) acceleration of the cold gas
  in the tail.

  \item The sub-grid model was developed and calibrated using simulations of the M82 outflow. Here, we apply it to an independent system without any modifications, except for the value of $f_\textrm{mix}$. Adopting a value of $f_\textrm{mix}$ approximately ten times larger than the fiducial value in \citetalias{Bollati26}, but still within the range allowed by its degeneracies, allowed us to quantitatively reproduce the observed gradient. This result suggests that galactic outflows, driven by internal feedback, and jellyfish tails, shaped by external winds, are governed by the same underlying multiphase physics, namely the interplay of mixing and drag between the cold and hot phases.

\end{itemize}

Our results are subject to limitations due to the idealised simulation setup, which does not account for the galaxy's infall or the time-varying properties of the ICM. Additionally, the CGM is modelled as a stationary effective wind rather than a dynamically evolving medium, neglecting turbulence which may contribute to the scatter of the observed metallicities along the tail that our simulations do not reproduce.
Further caveats are discussed in Appendix \ref{sec: other caveats}.

Despite these simplifications, our simulations provide a first, controlled
view of how mixing and drag shape the tails of jellyfish galaxies and their
metallicity, through a quantitative comparison with observations. 


\section*{Acknowledgments}

FB and RW acknowledge funding through a Leibniz Junior Research Group (project number J131/2022). TT acknowledges support by the European Research Council under ERC-AdG grant PICOGAL-101019746. ND acknowledges support by the German Research Foundation for the Research Grant (project ID 567737545).


\bibliographystyle{aa}
\bibliography{example}

\appendix
\section{Cooling and heating} \label{app:cooling}

We include heating and cooling processes in our simulations using pretabulated rates. The table spans a grid of density, temperature and metallicity encompassing, including a margin, those values that are encountered in our simulations. For each grid point, we assume that ionization and recombination processes are in equilibrium. We account for hydrogen and helium \citep{1992Cen} as well as metals \citep[][Chianti version 10.0.2]{1997Dere}. We include C, N, O, Ne, Mg, Si, S, Ca, and Fe as metals and scale their abundances according to the solar metallicity values of \citet{Asplund09} and the passive metallicity scalar in our simulations. A metagalactic UV-background is included as a source for photoionization and photoheating in dilute gas. We use the $z=0$ radiation field data of \citet{2019Puchwein}. 
Finally, we model optical-thin line-cooling of hydrogen and helium \citep{1992Cen} as well as of the metals (Chianti). Bremsstrahlungs cooling is modeled using the rates of \citet[][H and He]{2018Ziegler} and \citet[][metals]{1997Dere}. During the actual galaxy simulations, the resulting tables for the cooling and heating rates are interpolated according to the local density, temperature, and metallicity of each individual computational cell. 

\section{The initial condition} \label{app: IC}
\subsection{The galaxy} \label{app:galaxy}

To create an initial condition for the galaxy we assume that gravitational potential of the system follows the mass model of \citet[][Appendix A]{Poggianti19b}. 
That is, the galaxy consists of a stellar bulge with a \citet{Hernquist90} profile, mass $M_\textrm{b} = 3\times10^{10}\,M_\odot$ and half-mass radius $r_{1/2} = 1.2$\,kpc; a \citet{MiyamotoNagai75} stellar disc with mass $M_\textrm{d} = 2.5\times10^{11}\,M_\odot$ and scale parameters $a = 6$\,kpc and $b = 0.5$\,kpc; and a dark matter halo with an NFW profile \citep{NFW96}, mass $M_\textrm{DM} = 1.2\times10^{13}\,M_\odot$ and concentration $c = 9.8$. The total stellar mass is $M_\star = 2.8\times10^{11}\,M_\odot$.
The gas content of JW100 before stripping is not constrained by observations. We assume a total gas mass $M_\textrm{gas} = 10^{-1.5}\,M_\star \simeq 8.9\times10^{9}\,M_\odot$ 
based on the trends of \textsc{Hi} mass fraction as a function of stellar mass by \cite{Catinella18}. The gas is distributed in an exponential disc whose half-mass radius equals the stellar disc half mass radius, which, in the limit $b/a \ll 1$,  reads $R_{1/2}\simeq a/\sqrt{3} \simeq 3.46$\, kpc, corresponding to a gas disc scale length for the exponential profile\footnote{The factor 1.678 is found by requiring that the surface integral of the disc surface density $\Sigma(R) = M_\textrm{gas}/(2\pi R^2_\textrm{gas}) \exp (-R/R_\textrm{gas})$ up to $R_{1/2}$ gives $M_\textrm{gas}/2$.} $R_\textrm{gas} = R_{1/2}/1.678 \simeq 2.06$\,kpc. The gas disc has a temperature of $10^4$\,K and is set in vertical hydrostatic equilibrium, with rotation velocities in equilibrium with the total potential of stars and dark matter (self-gravity of the gas is not included).
The gaseous disc as described above is sampled with $2\times10^4$ cells/particles of mass $m_\textrm{gas} = 4.43\times10^5\,M_\odot$. In each cell of the galaxy, 90 per cent of the gas mass is assigned to the cold phase and the remaining 10 per cent to the hot phase.

Based on measurements by \cite{Franchetto20,Franchetto21grad}, we include in the disc galaxy a radial metallicity gradient:
\begin{equation}
    \log_{10} Z_\textrm{gal}(R) = \log_{10} Z_\textrm{gal}(R_\textrm{e}) - 0.04\,\left(\frac{R}{R_\textrm{e}} - 1\right),
    \label{eq:met_gradient}
\end{equation}
where $Z_\textrm{gal}$ is the metallicity in solar units and $R$ the cylindrical radius from the galaxy centre. We use the effective radius $R_\textrm{e} = 7.4$\,kpc and $Z_\textrm{gal}(R_\textrm{e}) = 3.55$. The latter corresponds to the observed $12+\log(\textrm{O/H}) = 9.24$ at $R_\textrm{e}$, for a solar value of 8.69 \citep{Asplund09}, assuming that oxygen traces the total metallicity. The metallicity is assigned to both phases of each cell and is tracked as a passive scalar. 

The galaxy is placed in a box of side $l_\textrm{box} = 431$\,kpc, centred at $(215.5, 215.5, 115.5)$\,kpc.
To mimic the misaligned incoming direction of the ICM wind with respect to the galaxy axis, the galaxy disc axis is inclined by $45^\circ$ with respect to the direction of the wind about the $y$ axis, in the positive $x-$direction. In the initial conditions the galaxy is surrounded by a background medium at rest with respect to it, with  $\rho_\textrm{bkgd} = 2\cdot 10^{-36} \text{g/cm}^3$, $T_\textrm{bkgd} = 10^4$\,K and cold mass fraction of ten per cent. The subsequent evolution is insensitive to the precise values adopted for this low-density background medium.
The stellar and dark matter components are not sampled, but enter in the simulation as analytic potentials. 
Although JW100 hosts an AGN, its gravitational and feedback effects are not included in our model.
This initial condition has been created with code \textsc{gd\_basic} by \cite{Lupi15}.

\subsection{The wind} \label{app:wind}

The wind experienced by the galaxy as it falls into the cluster is modelled
by injecting hot gas at the bottom of the box ($z=0$), blowing in positive $z-$direction. In
the cells of the slab $z\in[0,0.1\,l_\textrm{box}]$ we impose a density
$\rho_\textrm{wind}$, a temperature $T_\textrm{wind}$, a metallicity
$Z_\textrm{wind}$, and a velocity that increases linearly with height,
$v(z) = v_\textrm{wind}\,z/(0.1\,l_\textrm{box})$. For numerical reasons, a fraction $10^{-4}$ of the
injected mass is assigned to the cold phase, with the same velocity and
metallicity as the hot phase. We consider two sets of values for the injected
gas, corresponding to two different assumptions on the fate of the CGM of JW100.

In the first case we follow \citet{Poggianti19b}, who argued that the hot halo
of JW100 was removed early during infall. Using the criterion of
\citet{McCarthy08}, they estimated a CGM stripping timescale of
$\tau_\textrm{strip}\simeq15$\,Myr. In this picture the CGM is lost well before
the galaxy reaches its present position, and the ISM interacts directly with
the ICM. The wind therefore has the ICM properties measured by
\citet{Poggianti19b} with \textit{Chandra} in a control region at the same
clustercentric distance as JW100. 

The second case assumes that part of the CGM survives during infall, so that
the galaxy is still enveloped by its own hot halo, displaced and compressed by
the ICM. Recent simulations suggest that \citet{Poggianti19b} underestimate the
time needed to remove the CGM. \citet{Ghosh24} find that the
\citet{McCarthy08} criterion correctly predicts where the CGM is stripped, but
not how fast: the stripping timescale is set by the time needed for the ICM to
drag the CGM along. Applying this argument to JW100, they estimate a CGM
removal time of at least $\sim265$\,Myr, much longer than $\sim15$\,Myr. In particular, \citet{Ghosh24} show that the CGM downstream of the galaxy's gas disc may initially be shadowed from a direct hydrodynamic exposure to the ICM ram pressure, enabling its survival in the galaxy's wake. The surviving CGM subsequenlty mediates the ICM ram pressure to the ISM. In
their fiducial run, a JO201-like galaxy, the CGM shields the ISM, which
experiences less than 10 per cent of the imposed ram pressure for
$\sim200$\,Myr. Similarly, \citet{Sparre24} find that the CGM of an infalling
Milky Way-mass galaxy is stripped over a few hundred Myr, and that CGM gas
contributes much of the cold gas in the tail, either directly or after being
accreted onto the disc. These timescales are comparable to the time elapsed
since the onset of stripping in JW100, which the candidate ultraluminous X-ray
source in its tail suggests to be at most a few hundred Myr
\citep{Poggianti19b}. JW100 may therefore have retained a significant fraction
of its CGM until recently.
In this scenario we do not model the CGM explicitly. Instead, we account for it
through an \emph{effective} CGM wind: we inject a wind with the properties of
the CGM gas that the ICM pushes onto the galaxy, while the ICM itself is not
included in the simulation.


\subsection{Derivation of the effective CGM wind properties} \label{app:derivation CGM}
We derive the effective CGM properties in three steps.\\
\textit{(i) Unperturbed CGM.} We model the hot halo of JW100 as isothermal gas in hydrostatic equilibrium in the mass model of \citet[][Appendix A]{Poggianti19b}. 
 We adopt $T_\textrm{CGM} = 5.8\times10^{6}$\,K as suggested in \citet{Poggianti19b}. The density profile then follows from the given potential and the constraint of hydrostatic equilibrium given the assigned temperature.  
Following \citet{Poggianti19b}, we normalise the profile to the hot halo of NGC~1961, a spiral with the same stellar mass as JW100, observed in X-rays by \citet{Anderson16}. From its measured central ($r \simeq 8$\,kpc) entropy and temperature, the electron density is estimated, providing a constrain for the normalisation of our CGM density profile. Given the density profile of the CGM, we then take 
the gas at $r = 20$\,kpc as representative of the CGM that still envelops the galaxy. This inner, more bound gas is the most likely to survive during infall, consistent with the CGM lingering close to the disc in \citet{Ghosh24}. There the profile gives $\rho_\textrm{CGM} \simeq 1.6\times10^{-27}$\,g\,cm$^{-3}$. \\
\textit{(ii) Compression by the ICM.} The unperturbed CGM is far from pressure balance with the ICM: its thermal pressure at 20\,kpc is $\sim40$ times lower than $P_\textrm{ICM}$. Following \citet{Ghosh24}, we assume the CGM is compressed adiabatically until it reaches pressure equilibrium with the ICM, 
giving $\rho_\textrm{eff} \simeq 1.1\times10^{-26}$\,g\,cm$^{-3}$ ($\simeq1.9\,\rho_\textrm{ICM}$) and $T_\textrm{eff} \simeq 2.2\times10^{7}$\,K. 
We impose pressure balance with the ambient thermal pressure of the ICM, rather than with the total (thermal plus ram) pressure reached at the stagnation point ahead of the galaxy: the additional compression there develops self-consistently in the simulation. \\
\textit{(iii) Velocity.} With a density contrast $\chi = \rho_\textrm{eff}/\rho_\textrm{ICM} \simeq 1.9 > 1$, the compressed CGM is too heavy to be quickly entrained by the ICM. According to the drag model of \citet{Ghosh24}, the CGM reaches only a fraction of $v_\textrm{ICM}$ while it flows past the galaxy, with $v_\textrm{eff} \approx 0.2$--$0.3\,v_\textrm{ICM}$; we adopt $v_\textrm{eff} = 0.25\,v_\textrm{ICM} = 500$\,km\,s$^{-1}$. The ram pressure on the galaxy is then $\simeq12$ per cent of the ICM-only case, consistent with the strong shielding found by \citet{Ghosh24}. 

We stress that this effective wind is a simplified approach. A constant inflow neglects the transient nature of the CGM phase: in reality the CGM is eventually removed and the galaxy becomes exposed to the ICM. It also ignores the three-dimensional geometry of the displaced halo and the gravitational binding of its innermost parts. Finally, the halo normalisation is borrowed from NGC~1961 and is not directly measured in JW100.

\section{Analysis of the simulations}
\label{app:analysis}

\subsection{Projected maps and tail length of the cold gas}
\label{app:maps}

As H$\alpha$ emitting gas we take the cold phase of each cell, or the whole cell if its hot phase temperature is below $5\times10^{4}$\,K.  We rotate the simulation box so that the disc is seen at an inclination of
$75^\circ$, as JW100, with the wind approximately lying in the plane of the sky. 
We consider a slab with thickness of $60$\,kpc in the direction of the line of sight, with the center of the galaxy being half way at $30$\,kpc. We consider the cells with centres within this slab. Each cell is treated as a cube of side $V^{1/3}$, where $V$ is its volume, and its cold mass is shared equally among the pixels covered by its square footprint, which conserves mass. The map on the sky plane (the front side of the slab) has pixels of side $\simeq 63$\,pc, and $\Sigma_\mathrm{cold}$ is the cold mass in each pixel divided by the pixel area. Figure \ref{fig:Map}, left panel illustrates one such cold density map. The tail length $L_\mathrm{tail}$ is the largest distance from the galaxy centre reached by the region with $\Sigma_\mathrm{cold} \geq 0.1\,\mathrm{M_\odot\,pc^{-2}}$ that is connected to the disc. For each run we select the first snapshot with $L_\mathrm{tail} \geq 50$\,kpc; the corresponding times are listed in Table~\ref{tab:sims}.
The cold gas metallicity map is built similarly. 

The metallicity of the cold gas in a cell is that of the cold phase if hot phase temperature is above $5\times10^{4}$\,K, or the mass-weighted average of the metallicities of the two phases otherwise. We keep only cells where the volume density of the cold gas
exceeds $5\times10^{-29}$\,g\,cm$^{-3}$ to compute metallicity, to exclude low density cold gas in the wind which do not belong to the tail in creating the maps. The metallicity of each pixel is the
cold-mass-weighted average of the cells deposited on it, and we convert it to
an oxygen abundance as $12+\log({\rm O/H})=\log(Z/Z_\odot)+8.69$. In the projected maps as in Figure \ref{fig:Map} right panel, we show only pixels with a cold-gas
surface density $\Sigma_{\rm cold}\geq0.1\,{\rm M_\odot\,pc^{-2}}$.

\subsection{Metallicity profiles along the tail}
\label{app:profiles}

We extract the metallicity profiles directly from the metallicity projected maps. We first compute the mean direction of the
tail in the map, weighting by $\Sigma_{\rm cold}$ the pixels downstream of the
disc at projected distances between $10$ and $40$\,kpc from the centre. We then
assign to each pixel its distance along this direction, measured from the
projected major axis of the disc. Finally, we compute the
$\Sigma_{\rm cold}$-weighted median and the 10th and 90th percentiles of
$12+\log({\rm O/H})$ in $2$\,kpc bins between $0$ and $40$\,kpc of this distance.

\subsection{Acceleration of the cold gas}
\label{app:acc}

We measure the accelerations of the cold phase in 3D, using the cells within a
cylinder of radius $20$\,kpc whose axis passes through the galaxy centre and is
parallel to the wind direction ($z$ axis). The cylinder starts at the plane of
the disc and extends $40$\,kpc downstream, and we only consider cells with a
cold-phase density above $10^{-30}$\,g\,cm$^{-3}$. The distance along the tail
is measured along the wind direction, starting from the plane of the disc.
In each cell, the mixing and drag accelerations are computed as in
\citetalias{Bollati26}, Eq.~(36). Both accelerations are parallel to the relative
velocity between the phases, so their ratio does not depend on the direction
along which they are projected. Figure~\ref{fig:acc} shows the median and the
10th and 90th percentiles of $a_{\rm drag}/a_{\rm mix}$ in $2$\,kpc bins along
the tail, weighted by the cold-phase density.

\section{Drag and mixing contributions to the cold phase acceleration}
\label{app: acc ratio}
In our model, the drag acceleration of a cold cloud scales as $a_\mathrm{drag} \propto r_\mathrm{cl}^{-1}\,\chi^{-1}\,v_\mathrm{rel}^2$, where $r_\mathrm{cl}$ is the cloud size and $v_\mathrm{rel}$ the relative velocity between the cloud and the hot phase \citepalias[][Eqs.~8 and 10]{Bollati26}. The acceleration due to mixing scales as $a_\mathrm{mix} \propto f_\mathrm{mix}\,r_\mathrm{cl}^{-1}\,\chi^{-1/2}\,v_\mathrm{rel}^2$ \citepalias[][Eqs.~1, 2 and 6]{Bollati26}. Hence $a_\mathrm{drag}/a_\mathrm{mix} \propto f_\mathrm{mix}^{-1}\,\chi^{-1/2}$, independent of the cloud size and of the relative velocity. Since the clouds are in a constant pressure ratio with the hot phase, $\chi \propto T_\mathrm{h}/T_\mathrm{cl}$, with $T_\mathrm{cl} = 10^4$\,K. The effective CGM wind is colder than the ICM: in the tail, $T_\mathrm{h} \simeq 1.9\times10^{7}$\,K in {\labsim{g\_f02\_CGM}}, compared to $\simeq 4.1\times10^{7}$\,K in {\labsim{g\_f03}}. The lower $\chi$ and the lower $f_\mathrm{mix}$ of {\labsim{g\_f02\_CGM}} together increase $a_\mathrm{drag}/a_\mathrm{mix}$ by a factor $(0.03/0.02)\times(4.1/1.9)^{1/2} \simeq 2.2$, in agreement with the factor $\simeq 2.5$ measured in Fig.~\ref{fig:acc}.

\section{Metallicity dilution of the tail as a probe of the ISM gas acceleration mechanism}
\label{app:dilution}
\begin{figure*}
  \centering
  \includegraphics[width=0.9\linewidth]{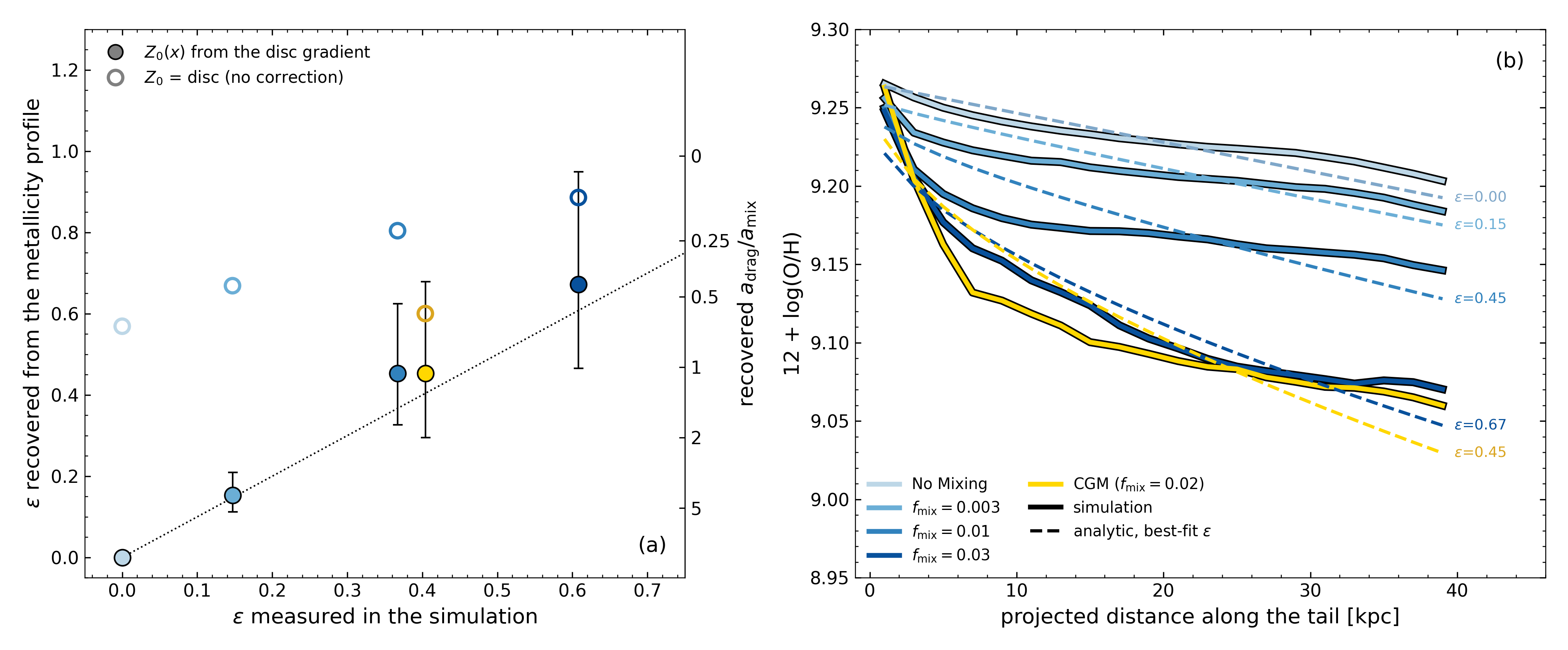}
  \caption{\textit{Left:} $\epsilon$ recovered from the metallicity profile of the tail versus $\epsilon$
measured from the forces in the simulations (dotted line: one-to-one). Filled circles include the disc
gradient (Eq.~\ref{eq:E6}); open circles assume a constant $Z_0$. \textit{Right:} simulated metallicity
profiles (solid) and analytic profiles of Eq.~(\ref{eq:E4}) with the best-fitting $\epsilon$ (dashed).
In both panels $\ell$ is fixed by the cold-gas velocity along the wind at $x_{\rm ref} = 25$\,kpc.}
  \label{fig:eps_recovery}
\end{figure*}
In this section we build a simple analytic model that links the mechanism accelerating the gas from the
ISM into the tail to the metallicity dilution that this gas undergoes while it is accelerated.
The model requires the following observational inputs: i) the metallicity gradient along the tail;
ii) the metallicity gradient in the galactic disc; iii) the metallicity of the hot wind and its velocity upstream of the galaxy; and iv) at least one
measurement of the velocity of the cold gas in the tail along the wind direction.
From these inputs, the model described below allows us to estimate the relative role of mixing and drag
in accelerating the cold gas that forms the tail.

We first consider a cold cloud of mass $m_\textrm{cl}$ and metallicity $Z_0$ in the galaxy. Once in the
tail, the cloud is accelerated both by mixing with the hot wind and by drag. Mass growth through mixing
transfers momentum to the cloud, accelerating it, and at the same time brings the lower metallicity of the
hot wind into the cloud. If $\dot{m}_\textrm{g}$ is the rate at which the cloud gains mass from the hot
phase, the mixing acceleration and the rate of change of the cold-phase metallicity are
\begin{align}
  &\frac{{\rm d}v_\textrm{cl,mix}}{{\rm d}t}
   = \frac{\dot{m}_\textrm{g}}{m_\textrm{cl}}\,v_\textrm{rel}, \\
  &\frac{{\rm d}Z_\textrm{c}}{{\rm d}t}
   = \frac{\dot{m}_\textrm{g}}{m_\textrm{cl}}\bigl(Z_\textrm{h}-Z_\textrm{c}\bigr),
\end{align}
where $Z_\textrm{c}$ and $Z_\textrm{h}$ are the metallicities of the cold and hot phases, respectively.
Mass loss from the cloud changes neither its velocity nor its metallicity, because the lost material has
the same velocity and metallicity as the cloud. Eliminating $\dot{m}_\textrm{g}\,{\rm d}t/m_\textrm{cl}$
from the equations above gives
\begin{equation}
  \frac{{\rm d}Z_\textrm{c}}{Z_\textrm{h}-Z_\textrm{c}}
  = \frac{{\rm d}v_\textrm{cl,mix}}{v_\textrm{rel}}
  = \frac{\epsilon\,{\rm d}v_\textrm{cl}}{v_\textrm{rel}},
  \label{eq: metveleq}
\end{equation}
where $\epsilon=(1+a_\textrm{drag}/a_\textrm{mix})^{-1}$ is the fraction of the cloud acceleration due to
mixing.

Eq.~(\ref{eq: metveleq}) can be integrated analytically under three assumptions: i) both the mixing and
the drag accelerations scale as $v_{\rm rel}^2$ (Appendix~\ref{app: acc ratio}), so that $\epsilon$ is
nearly constant along the tail (Fig.~\ref{fig:acc}); ii) the metallicity of the hot wind, $Z_\textrm{h}$,
varies slowly along the cloud trajectory and can be taken as constant; iii) the hot phase moves with a
roughly constant velocity $v_{\rm h}$. With $v_{\rm rel} = v_{\rm h} - v_{\rm cl}$,
Eq.~(\ref{eq: metveleq}) then integrates to
\begin{equation}
  \frac{Z_{\rm c}(x) - Z_{\rm h}}{Z_0 - Z_{\rm h}} =
  \left(\frac{v_{\rm h} - v_{\rm cl}(x)}{v_{\rm h} }\right)^{\epsilon},
  \label{eq:E4}
\end{equation}
where $x$ is the coordinate along the tail and we assumed that at the base of the tail $v_\textrm{cl}(x\simeq0) = 0$. Eq.~(\ref{eq:E4}) relates the metallicity gradient along the
tail to the velocity profile of the cold gas through $\epsilon$: for a given velocity profile, the larger
the contribution of mixing to the acceleration, the stronger the metallicity dilution.

We now show that this simple model can be used to infer $\epsilon$, and hence
$a_{\rm drag}/a_{\rm mix} = 1/\epsilon - 1$, directly from observations. To this end, we make an
additional assumption on the velocity profile: the gas leaves the disc at rest and is
accelerated as ${\rm d}v_{\rm cl}/{\rm d}t = v_{\rm rel}^2/\ell$, since both drag and mixing scale as
$v_{\rm rel}^2$. Here, $\ell$ is a free parameter we use to parameterize the cold gas velocity profile in the tail. 
For a steady tail, integrating this equation gives
\begin{equation}
  \ln\frac{v_{\rm rel}(x)}{v_{\rm h}} + \frac{v_{\rm h}}{v_{\rm rel}(x)} - 1  = \frac{x}{\ell}.
  \label{eq:E7}
\end{equation}
The only free parameter of Eq.~(\ref{eq:E7}), $\ell$, can therefore be fixed with a single measurement of
the cold-gas velocity, $v_\textrm{cl}(x_\textrm{ref})$, at some point $x_\textrm{ref}$ along the tail.

Finally, a metallicity gradient in the disc can produce a gradient in the tail even without any mixing,
because the outside-in stripping of a disc with a radial gradient places progressively more metal-poor gas
further along the tail (run {\labsim{g\_f0}}). To avoid attributing this gradient to mixing, $Z_0$ in
Eq.~(\ref{eq:E4}) must be the metallicity that the cold gas would have at a given $x$ in the absence of
mixing, which can be estimated from the metallicity gradient of the disc. Since the disc gradient is
exponential in radius (Eq.~\ref{eq:met_gradient}), we take
\begin{equation}
  Z_0(x) = Z_{\rm max} \left(\frac{Z_{\rm min}}{Z_{\rm max}}\right)^{x/L_{\rm tail}},
  \label{eq:E6}
\end{equation}
where $Z_{\rm max}$ is the metallicity at the base of the tail, $Z_{\rm min}$ is the disc metallicity
extrapolated to the outer edge of the original gas disc, $R_{\rm out}$, and $L_{\rm tail}$ is the length of
the tail. Eqs.~(\ref{eq:E4}), (\ref{eq:E7}) and (\ref{eq:E6}) provide all the ingredients to build the analytic
metallicity profile $Z_{\rm c}(x)$, which can be compared with observations to fit $\epsilon$. 

We tested this procedure by treating the projected maps of our runs as observations. In each 2\,kpc bin of
projected distance we take the $\Sigma_{\rm cold}$-weighted median of $12 + \log({\rm O/H})$ (Fig. \ref{fig:profiles}), and we fix
$\ell$ with the $\Sigma_{\rm cold}$-weighted mean velocity of the cold gas along the wind direction at
$x_{\rm ref} \simeq 25$\,kpc. We adopt $Z_{\rm h} = 0.36\,Z_\odot$, $R_{\rm out} = 20$\,kpc,
$L_{\rm tail} = 50$\,kpc, and $v_{\rm h}$ equal to the velocity of the wind upstream of the galaxy
($\simeq 2000$ and $\simeq 870\,{\rm km\,s^{-1}}$ in the ICM and CGM runs,
respectively\footnote{The CGM wind is injected subsonically (Mach number $\simeq 0.7$) and expands towards
the low-pressure outflow region at the downstream end of the box as a rarefaction wave, which accelerates
and rarefies it: upstream of the galaxy its velocity is $\simeq 870\,{\rm km\,s^{-1}}$ and its density
$\simeq 0.6$ times the injected one. The supersonic ICM wind keeps its injected
properties.}). For a given $\epsilon$, Eqs.~(\ref{eq:E4}), (\ref{eq:E7}) and (\ref{eq:E6}) predict the
metallicity in each bin; the best-fitting $\epsilon$ is the value that minimizes the sum of the squared
differences between the predicted and measured $12 + \log({\rm O/H})$ over the first 40\,kpc. We then
compare it with the value of $\epsilon$ measured directly from the forces acting on the cold gas
(Fig.~\ref{fig:acc}).

The left panel of Fig.~\ref{fig:eps_recovery} shows the result. If the disc gradient is ignored and $Z_0$
is taken as constant and equal to the metallicity at the base of the tail, $Z_{\rm max}$, the role of
mixing is overestimated ($\epsilon \simeq 0.6$--0.9 in all runs), because the gradient produced by
outside-in stripping alone is attributed to mixing. Taking $Z_0(x)$ into account, instead, we recover
$\epsilon = 0$ for {\labsim{g\_f0}} and values of $\epsilon$ consistent with those measured in the other
runs. Error bars show the 16th--84th percentile range of the values of $\epsilon$ recovered in 2000 Monte Carlo realizations, in which $Z_{\rm h}$, $v_{\rm h}$ and $v_{\rm cl}(x_{\rm ref})$ are drawn from Gaussian
distributions centred on their nominal values, with standard deviations of $0.1\,Z_\odot$, 20 and
20 per cent, respectively.
The right panel shows the metallicity profiles of the simulations together with those given by
Eq.~(\ref{eq:E4}) for the best-fitting values of $\epsilon$. 

This model also explains why {\labsim{g\_f03}} and {\labsim{g\_f02\_CGM}} both reproduce the observed
metallicity gradient despite the different wind properties.  The dilution at a given $x$ depends only on $(1 - v_{\rm cl}/v_{\rm h})^{\epsilon}$. In
{\labsim{g\_f02\_CGM}} the cold gas reaches a larger fraction of the wind velocity, but a smaller fraction of its acceleration is due to mixing
($\epsilon \simeq 0.4$ instead of $\simeq 0.6$). The two effects compensate: at $x = 40$\,kpc,
$(1 - v_{\rm cl}/v_{\rm h})^{\epsilon} \simeq 0.65$--0.7 in both runs, which gives almost the same dilution.

Applying this simple model to observational samples of jellyfish galaxies will allow us to constrain the relative importance of mixing and drag in accelerating cold gas in the tails, providing observational benchmarks for models of multiphase gas mixing and drag.

\section{Further caveats}
\label{sec: other caveats}

Our simulations do not include star formation and feedback, and we do not explicitly include a CGM. These aspects would result in an evolution of the gas-phase metallicity that we do not account for in our simulations.
\par The inclusion of star formation would enrich the gas phase further, and feedback would additionally contribute to redistributing the enriched gas. In the context of jellyfish galaxies, this could be relevant given that, firstly, galaxies undergoing ram pressure stripping are often found to exhibit enhanced star formation rates (SFRs) in their discs \citep[e.g.,][]{Vulcani2018}, and, secondly, the tails of jellyfish galaxies may host in-situ star formation \citep{Vulcani2018}. Increased disc star formation could have an effect on both the normalization and the slope of the disc metallicity profile. Tail star formation would provide a source of in-situ enrichment of the tails of jellyfish galaxies although the magnitude of tail star formation is typically smaller or much smaller than that of the disc star formation \citep{Vulcani2018}. Accounting for enrichment of the ISM and the tail gas via star formation might require a higher degree of mixing than inferred from our calibration in order to reproduce the same observed metallicity gradient.
\par Explicitly including a CGM would, in turn, provide a reservoir of low-metallicity gas. Accretion from the CGM onto the galaxy's disc could reduce the net metal enrichment of the ISM and would potentially affect the disc's metallicity profile which in turn affects the tail metallicity. The importance of accretion from the CGM is likely influenced by the ICM ram pressure.
\par \citet{Franchetto20} and \citet{Franchetto21grad} present observational results that allow to roughly estimate the extent to which the disc metallicity of galaxies undergoing ram-pressure stripping evolves. They therefore provide constraints on the potential importance of the neglected metallicity evolution in the ISM. \citet{Franchetto20} report that the gas-phase metallicity at the effective disc radii of stripped and cluster galaxies is on average similar to the gas phase metallicity in their reference field galaxies when considering galaxies of high stellar masses such as JW100. Further, \citet{Franchetto21grad} conclude that differences in the disc metallicity gradients between ram-pressure stripped and field galaxies are small. Together with the fact that the full evolution of jellyfish galaxies takes place on timescales of $\sim1\mathrm{Gyr}$ \citep{Jaffe2018} of which our analysis only covers a small excerpt ($\sim0.1\mathrm{Gyr}$), we assume the aforementioned processes to only have small effects on our considerations. 
Future high-resolution wind-tunnel simulations that follow galaxies along their orbits in cosmological environments and that include star formation and a CGM are required for a detailed analysis of the metallicity evolution of jellyfish galaxies (Dusch et al., in prep.)

Another caveat of the simulations presented here is the absence of magnetic fields. Idealized cloud crushing simulations suggest that the inclusion of magnetic fields leads to a suppression of fluid instabilities, 
 potentially reducing the amount of mixing between the stripped gas and the hot wind. Indeed, accordingly reduced mixing in jellyfish galaxy tails has been reported by \citet{Lee2026} based on a comparison of hydrodynamic and magneto-hydrodynamic wind-tunnel simulations. 
Our subgrid model for mixing is based on cloud-crushing simulations that neglect magnetic fields (see \citealt{Fielding22}), and therefore does not explicitly account for their suppression of mixing. However, calibrating the mixing strength against observations allows such effects to be implicitly absorbed into the normalization of $f_{\rm mix}$, effectively accounting for processes present in real galaxies but not explicitly captured by our model.

\end{document}